\documentclass[12pt,journal,onecolumn]{IEEEtran}
\usepackage[T1]{fontenc}
\usepackage{amsmath,amssymb,mathtools,bm,array,booktabs,cite}
\usepackage[hidelinks]{hyperref}
\allowdisplaybreaks[2]
\newcounter{theorem}
\newcounter{lemma}
\hypersetup{pdftitle={A Linear Sparsity Guarantee on Random Supports for Subsampled Unitary Matrices},
  pdfauthor={Zirui Chen, Yongsheng Zhang, Yifei Ji, Zhen Dong, and Weijian Liu}}
\begin{document}
\title{A Linear Sparsity Guarantee on Random Supports for Subsampled Unitary Matrices}
\author{Zirui~Chen, Yongsheng~Zhang, Yifei~Ji,
  Zhen~Dong, and Weijian~Liu
  \thanks{Z. Chen, Y. Zhang, Y. Ji, and Z. Dong are with the College of Electronic Science and Technology, National University of Defense Technology, Changsha 410073, China (e-mail: chenzirui0115@163.com, jyfnudt@163.com, zyscn2024@163.com, and dongzhen@nudt.edu.cn).}%
  \thanks{W. Liu is with the Wuhan Electronic Information Institute, Wuhan 430019, China (e-mail: liuvjian@163.com).}}
\maketitle

\begin{abstract}
We study exact recovery by basis pursuit (BP) on random supports when the rows of a unitary matrix are sampled uniformly. Let $\bm{U}\in\mathbb{C}^{N\times N}$ be unitary and satisfy $\max_{i,j}\lvert U_{ij}\rvert\le B/\sqrt N$. For a sampling fraction $\gamma\in(0,1)$, we choose a set of $M=\lceil\gamma N\rceil$ rows of $\bm{U}$ uniformly at random to form the sensing matrix $\bm{A}\in\mathbb{C}^{M\times N}$. Independently of the sampled rows, the support $\mathcal S$ is drawn uniformly from the $k$-element subsets of $\{1,\ldots,N\}$. For every fixed $\gamma$ and $B\ge1$, there is a constant $c_{\gamma,B}>0$ such that, when $k\le c_{\gamma,B}M$, BP recovers every $\bm{x}\in\mathbb{C}^N$ supported on $\mathcal S$ exactly and uniquely with high probability. This linear sparsity guarantee is order-optimal. The result applies to all unitary matrices satisfying this bound for a fixed $B$, including discrete Fourier matrices, discrete cosine matrices, and Walsh-Hadamard matrices. The proof first approximates a Bernoulli-Gaussian vector using independent batches of rows. Then, the Sudakov-Fernique inequality and concentration for convex Lipschitz functions are used to establish the null space property on $\mathcal S$.
\end{abstract}


\section{Introduction}
Sparse recovery aims to reconstruct a vector with few nonzero entries from linear measurements. Given a sensing matrix $\bm{A}\in\mathbb{C}^{M\times N}$ and $\bm{y}=\bm{A}\bm{x}$, the most basic approach is to recover the sparse vector by solving the $\ell_0$ minimization problem~\cite{de}
\begin{equation}
 \min_{\bm{z}\in\mathbb{C}^N}\lVert \bm{z}\rVert_0\quad\text{s.\,t.}\ \bm{y}=\bm{A}\bm{z},
 \label{eq:l0-intro}
\end{equation}
where $\lVert \bm{z}\rVert_0=|\operatorname{supp}(\bm{z})|$. For a general sensing matrix, the problem in \eqref{eq:l0-intro} is NP-hard~\cite{nat,ak}. Basis pursuit (BP) relaxes the $\ell_0$ problem to $\ell_1$ minimization~\cite{cds}
\begin{equation}
 \min_{\bm{z}\in\mathbb{C}^N}\lVert \bm{z}\rVert_1\quad\text{s.\,t.}\ \bm{y}=\bm{A}\bm{z},
 \label{eq:l1-intro}
\end{equation}
where $\lVert \bm{z}\rVert_1=\sum_{i=1}^N|z_i|$.
For a sensing matrix $\bm{A}$, how fast can the sparsity $k$ grow with the number of measurements $M$ while BP guarantees exact recovery?

Independent Gaussian measurements provide a benchmark. Owing to rotational invariance, recovery guarantees for real Gaussian matrices can be characterized using high-dimensional probability and convex geometry~\cite{almt}. For a fixed distortion small enough to guarantee uniform exact recovery by BP, the restricted isometry property (RIP) holds with high probability when $M\ge c k\log(\mathrm eN/k)$, which is an optimal order~\cite{bdw,foucart}. Throughout, $c$ denotes a positive constant, and subscripts indicate the parameters on which a constant may depend. For exact recovery by BP, the recovery threshold for Gaussian matrices gives a positive constant $c_\gamma$ such that, if $M/N\to\gamma\in(0,1)$ and $k\le c_\gamma M$, BP recovers all $k$-sparse signals simultaneously with high probability~\cite{almt,donoho06}. Therefore, linear sparsity is attainable when $\gamma$ is fixed. It is also the largest possible order because the restriction of the sensing matrix to any $k>M$ coordinates has a nontrivial null space.

In many applications, the physics determines the measurements. For instance, sampling rows of the discrete Fourier matrix yields only partial observations of the signal. Such matrices are commonly used in magnetic resonance imaging, radar signal processing, and wireless communications~\cite{mri,radar,ofdm,sparseisar}. Existing theory follows two main approaches. The first requires one matrix to work for all supports of size $k$~\cite{ctu,rv,cgv,bourgain,hr,bik,iklm,bikhalf,krause}. The second gives high-probability recovery guarantees for a signal on a fixed support or on a random support~\cite{crt,cp,tropp,rs}. The first approach generally imposes a stronger requirement.

We compare the recovery guarantees through sufficient conditions on the number of measurements. For uniform recovery guarantees from randomly sampled Fourier rows, Cand\`es and Tao~\cite{ctu} obtained an RIP bound of $M\ge c k\log^6 N$. Rudelson and Vershynin~\cite{rv} improved this bound to $M\ge c k\log^4 N$. Subsequent bounds for the RIP include $M\ge c k\log^3(2k)\log N$ by Cheraghchi et al.~\cite{cgv}, $M\ge c k\log(2k)\log^2 N$ by Bourgain~\cite{bourgain}, and $M\ge c k\log^2(2k)\log N$ by Haviv et al.~\cite{hr}. For a subsampled unitary matrix whose entries all have the same modulus, Burstein et al.~\cite{bik} give the following RIP guarantee. For fixed $0<\varepsilon<1/4$ and $b>0$, it suffices that
\[
 c_{\varepsilon,b}\,k\log\!\left(\frac{2\mathrm eN}{k}\right)\log(2k)\le M\le\frac N2,
\]
in which case the failure probability is at most $C_{\varepsilon,b}N^{-b}$ for a constant $C_{\varepsilon,b}>0$. Iosevich et al.~\cite{iklm} also derived a uniform recovery guarantee for bounded orthonormal systems subject to random losses. For unitary matrices $\bm{U}$ satisfying $\max_{i,j}|U_{ij}|\le B/\sqrt N$ for a fixed $B$, Burstein et al.~\cite{bikhalf} used a sharper norm estimate to obtain uniform BP recovery guarantees at sparsity of order $N/(\log N\log\log N)$ with high constant probability from a proportional number of row draws with replacement. The $\Lambda(p)$ selection theorem~\cite{krause} also yields a guarantee of uniform BP recovery at linear sparsity via the null space criterion. However, the sampling model for this guarantee omits a uniformly chosen set of $\lceil N^{2/p}\rceil$ rows for fixed $p>2$, so $M/N\to1$. This excludes any fixed sampling fraction $\gamma\in(0,1)$.

Nonuniform guarantees can be obtained for a fixed signal or for a randomly drawn support. For a fixed $k$-sparse signal, Cand\`es, Romberg, and Tao~\cite{crt} proved that BP recovers the signal exactly from $M$ Fourier rows sampled uniformly without replacement. For any fixed $b>0$, the failure probability is $O(N^{-b})$ when $M\ge c_b k\log N$. The RIPless theory of Cand\`es and Plan~\cite{cp} gives exact recovery of a fixed sparse signal from independent isotropic random measurements. For a fixed target failure probability $\eta$ and sufficiently large $N$, the RIPless guarantee holds when $M\ge c_\eta\kappa k\log N$, where $\kappa$ bounds the squared coordinate magnitudes of the isotropic measurement vectors.

For a uniformly random support and nonzero coefficients with independent uniform phases, Tropp~\cite{tropp} proved exact recovery with probability at least $1-\eta$ when $\mu^2 k\log N+(k/N)\|\bm{\Phi}\|_2^2\le c_\eta$, for fixed $0<\eta<1$. Here $\bm{\Phi}\in\mathbb{C}^{M\times N}$ has unit-norm columns, $\mu=\max_{i\ne j}|\langle\bm{\phi}_i,\bm{\phi}_j\rangle|$ is the mutual coherence, and $\|\bm{\Phi}\|_2$ is its spectral norm. For a fixed sampling ratio $\gamma$, even when the coherence attains the Welch bound~\cite{welch}, the above guarantee retains a logarithmic loss, that is, $k\le c_{\gamma,\eta}M/\log N$. Ruetz and Schnass~\cite{rs} used mutual coherence and a weighted hollow Gram matrix to analyze BP with random supports and independent random signs. For a real equal-modulus orthonormal matrix sampled at a fixed $\gamma$, the guarantee is $k\le c_{\gamma,b}M/\log N$ with failure probability at most $2N^{-b}$ when the rows and support are drawn independently and uniformly and the columns are normalized.

For uniform row sampling from arbitrary deterministic unitary matrices with a uniform entry bound and a fixed sampling fraction $\gamma\in(0,1)$, existing guarantees retain a logarithmic loss. In this paper, for a unitary matrix $\bm{U}$ satisfying $\max_{i,j}|U_{ij}|\le B/\sqrt N$, we prove that, when $k\le c_{\gamma,B}M$, BP simultaneously recovers all complex signals supported on the random support $\mathcal S$ with high probability. This gives the optimal linear order for discrete Fourier matrices, discrete cosine matrices, and Walsh-Hadamard matrices, among others. First, using independent batches of rows and Gaussian concentration, we approximate a Bernoulli-Gaussian vector in the $\ell_\infty$ norm by a vector in the sampled row space. Second, Gaussian process comparison converts this approximation into a bound on the expected maximum fraction of $\ell_1$ mass that a nonzero null vector can place on a random support. Finally, concentration for convex Lipschitz functions shows that this fraction is less than one half with high probability. A coupling transfers the bound to uniform samples of exactly $M$ rows and $k$ signal coordinates, yielding the null space property (NSP) and hence simultaneous BP recovery for all complex signals supported on $\mathcal S$.

Section~\ref{sec:tools} introduces the notation and probabilistic tools. Section~\ref{sec:main} states the main results. Section~\ref{sec:proof} establishes the new lemmas and proves the theorem. Section~\ref{sec:conclusion} concludes the paper.

\section{Notation and Probabilistic Tools}\label{sec:tools}
In this paper, vectors and matrices are in bold italic, the complex and real fields are denoted by $\mathbb{C}$ and $\mathbb{R}$, respectively, and $\mathrm i=\sqrt{-1}$. We write $\mathbb{P}(E)$ for the probability of an event $E$ and $\mathbb{E}X$ for the expectation of a random variable $X$. The range and null space of a matrix $\bm{A}\in\mathbb{C}^{M\times N}$ are $\operatorname{ran}\bm{A}=\{\bm{A}\bm{v}:\bm{v}\in\mathbb{C}^N\}$ and $\ker\bm{A}=\{\bm{v}\in\mathbb{C}^N:\bm{A}\bm{v}=\bm{0}\}$, respectively. The matrix $\bm{A}^*$ is the conjugate transpose of $\bm{A}$. The complex inner product is $\langle \bm{v},\bm{h}\rangle=\sum_i\overline{v_i}h_i$. For a map $F$ between Euclidean spaces, the Lipschitz constant is $\operatorname{Lip}(F)=\sup_{x\ne y}\lVert F(x)-F(y)\rVert_2/\lVert x-y\rVert_2$. The notation $x\mapsto F(x)$ specifies the image of $x$, and $\to$ denotes convergence. We write $\odot$ for the Hadamard (elementwise) product, $s_+=\max\{s,0\}$ for the positive part, and $\lceil t\rceil$ for the least integer at least $t$. The logarithm $\log$ is natural and $\log_2$ has base two. The vector $\bm{1}_{\mathcal R}$ denotes the indicator vector of $\mathcal R$. For a vector $\bm{v}$, $\bm{v}_{\mathcal S}$ denotes the subvector indexed by $\mathcal S$. For a matrix $\bm{A}$, $\bm{A}_{\mathcal R,:}$ and $\bm{A}_{:,\mathcal S}$ denote the submatrices formed by the rows indexed by $\mathcal R$ and the columns indexed by $\mathcal S$, respectively. We write $N^{-\omega(1)}$ for a quantity that is $o(N^{-D})$ for every fixed $D>0$. The symbols $O(\cdot)$ and $o(\cdot)$ denote an asymptotic upper bound and a ratio tending to zero, respectively.

The inequalities needed for the proof are listed below.

\emph{Bernstein's inequality for bounded distributions}~\cite[Theorem~2.9.5]{versh}. Let $X_i$ be independent, centered real random variables with $|X_i|\le H$ and $\sum_i\mathbb{E}X_i^2\le V$. Then, for $s>0$,
\begin{equation}
 \mathbb{P}\left\{\left|\sum_iX_i\right|>s\right\}
 \le2\exp\left(-\frac{s^2}{2(V+Hs/3)}\right).
 \label{eq:bern}
\end{equation}
If $X_i$ takes values in an interval of length $d_i$, Hoeffding's inequality~\cite[Theorem~2]{hoeff} bounds the same probability by $2\exp(-2s^2/\sum_i d_i^2)$. For complex sums we apply the real inequalities separately to the real and imaginary parts.

\emph{Gaussian concentration and the Sudakov-Fernique inequality}~\cite[Theorems~5.2.3 and~7.2.8]{versh}. If $\bm{g}$ is a standard Gaussian vector in a real Euclidean space and $F$ is a real-valued $D$-Lipschitz function, then for some absolute constant $c_0>0$,
\[
 \mathbb{P}\{|F(\bm{g})-\mathbb{E}F(\bm{g})|>s\}\le2\exp(-c_0s^2/D^2).
\]
The Sudakov-Fernique inequality compares centered Gaussian processes $(X_i)$ and $(Y_i)$ indexed by the same finite set. If $\mathbb{E}(X_i-X_j)^2\le\mathbb{E}(Y_i-Y_j)^2$ for every pair of indices, then $\mathbb{E}\max_iX_i\le\mathbb{E}\max_iY_i$.

\emph{Convex concentration}~\cite[Corollary~4]{meckes}. Suppose that the real coordinates of $\bm{d}$ are independent and each takes values in an interval of length at most one. If $F$ is convex on the ambient Euclidean space and $D$-Lipschitz with $D>0$, then for a median $m_F$ of $F(\bm{d})$,
\begin{equation}
 \mathbb{P}\{|F(\bm{d})-m_F|\ge s\}\le4\exp[-s^2/(4D^2)].
 \label{eq:convex}
\end{equation}
Bernoulli coordinates take values in $[0,1]$, so the bound applies to independent Bernoulli variables even when their success probabilities differ.

\emph{Markov's inequality}~\cite[Proposition~1.6.2]{versh}. For $X\ge0$ and $t>0$,
\[
 \mathbb{P}\{X\ge t\}\le\frac{\mathbb{E}X}{t}.
\]
Applying this inequality to $X=\exp(\lambda Y)$ gives the exponential Markov bound. In particular, for independent real random variables $X_i$ and $\lambda>0$,
\[
 \mathbb{P}\left\{\sum_iX_i\ge nv\right\}
 \le e^{-\lambda nv}\prod_i\mathbb{E}e^{\lambda X_i}.
\]
This bounds the upper tail of an independent sum by applying Markov's inequality to its exponential.

Finally, we recall the NSP criterion for BP~\cite{foucart}. For any vector $\bm{x}$ supported on a coordinate set $\mathcal S$, we set $\bm{y}=\bm{A}\bm{x}$. If $\lVert \bm{h}_{\mathcal S}\rVert_1<\lVert \bm{h}_{\mathcal S^c}\rVert_1$ for every nonzero $\bm{h}\in\ker\bm{A}$, then $\bm{x}$ is the unique solution of BP.

\section{Main Results}\label{sec:main}
\subsection{Main Theorem}
The deterministic unitary matrix is denoted by $\bm{U}\in\mathbb{C}^{N\times N}$ and satisfies $\bm{U}^*\bm{U}=\bm{I}$. Fix a sampling fraction $\gamma\in(0,1)$ and set $M=\lceil\gamma N\rceil$. The row set $\mathcal R$ and support $\mathcal S$ are drawn independently and uniformly from the subsets of $\mathcal I_N=\{1,\ldots,N\}$ of sizes $M$ and $k$, respectively. The sensing matrix is
\begin{equation}
 \bm{A}=\bm{U}_{\mathcal R,:}\in\mathbb{C}^{M\times N}.
 \label{eq:sensing}
\end{equation}
For the observation $\bm{y}=\bm{A}\bm{x}$, we recover $\bm{x}$ by solving
\begin{equation}
 \min_{\bm{z}\in\mathbb{C}^N}\lVert \bm{z}\rVert_1
 \quad\text{s.\,t.}\ \bm{y}=\bm{A}\bm{z}.
 \label{eq:bp}
\end{equation}

\begin{trivlist}
\item\leavevmode\refstepcounter{theorem}%
\makeatletter
\NR@gettitle{Linear guarantee on random supports}%
\makeatother
\label{th:main}%
\hspace{\parindent}{\itshape Theorem \thetheorem{} (Linear guarantee on random supports):}\hspace{.5em}%
For fixed $\gamma\in(0,1)$ and $B\ge1$, there exists a constant $c_{\gamma,B}>0$ such that for every $b>0$ and all sufficiently large $N$, the following holds. For a unitary matrix $\bm{U}\in\mathbb{C}^{N\times N}$ with $\max_{i,j}\lvert U_{ij}\rvert\le B/\sqrt N$ and an integer $k$ satisfying
\begin{equation}
 0\le k\le c_{\gamma,B}M,
 \label{eq:ksparse}
\end{equation}
the independently sampled sets $\mathcal R,\mathcal S$ satisfy
\begin{equation}
 \lVert \bm{h}_{\mathcal S}\rVert_1\le\frac13\lVert \bm{h}\rVert_1
 \label{eq:nsp}
\end{equation}
for every $\bm{h}\in\ker\bm{A}$ simultaneously, with probability at least $1-N^{-b}$. On this event, BP uniquely recovers every $\bm{x}\in\mathbb{C}^N$ such that $\operatorname{supp}(\bm{x})\subseteq\mathcal S$. One may take $c_{\gamma,B}=C_0/[B^2\log(\mathrm e B^2/\gamma)]$ for an absolute constant $C_0>0$.
\end{trivlist}

Once the rows and support have been drawn, \eqref{eq:nsp} holds for the entire complex null space at once. The required size of $N$ depends on $\gamma$, $B$, and $b$. The sparsity order in Theorem~\ref{th:main} is optimal. If $k>M$, for every $k$-element support $\mathcal S$, the submatrix $\bm{A}_{:,\mathcal S}\in\mathbb{C}^{M\times k}$ has a nonzero null vector, and two distinct signals supported on $\mathcal S$ have identical measurements. In this case, no algorithm can recover every signal on that support uniquely. Therefore, for simultaneous recovery on the support, $k$ can grow at most linearly with $M$. For fixed $B$, the guaranteed sparsity fraction $c_{\gamma,B}=C_0/[B^2\log(\mathrm e B^2/\gamma)]$ exhibits only inverse-logarithmic decay as the sampling fraction $\gamma$ decreases, consistent with recovery bounds for Gaussian random matrices~\cite{bdw}.

The constant $1/3$ in \eqref{eq:nsp} gives a fixed margin below the NSP threshold of $1/2$, ensuring stable BP recovery for signals approximately supported on $\mathcal S$. Let $\bm{x}+\bm{h}$ be a solution of BP for the measurements $\bm{y}=\bm{A}\bm{x}$. Optimality and the triangle inequality give $\lVert \bm{h}_{\mathcal S^c}\rVert_1-\lVert \bm{h}_{\mathcal S}\rVert_1\le2\lVert \bm{x}_{\mathcal S^c}\rVert_1$. On the event in \eqref{eq:nsp}, this gives $\lVert \bm{h}\rVert_1\le6\lVert \bm{x}_{\mathcal S^c}\rVert_1$. Thus, the $\ell_1$ tail outside $\mathcal S$ controls the recovery error.

\subsection{Examples}
Theorem~\ref{th:main} holds for many commonly used sensing matrices. Once a class of unitary matrices is specified with an entry bound $B/\sqrt N$, where $B$ is independent of $N$, the constant $c_{\gamma,B}$ depends only on the sampling fraction $\gamma$. The normalized discrete Fourier matrix has entries $U_{rj}=N^{-1/2}\exp(-2\pi\mathrm i rj/N)$ with modulus $N^{-1/2}$, and thus $B=1$. Similarly, the Walsh-Hadamard matrix admits $B=1$. Another example is the discrete cosine matrix. All standard types of discrete cosine matrices satisfy the entry bound after orthonormalization~\cite{strang}. Taking type~II as an example, we write its entries as
\[
 U_{rj}=a_r\cos\!\left(\frac{\pi r(j+1/2)}{N}\right),\quad
 a_0=\frac1{\sqrt N},\quad a_r=\sqrt{\frac2N}\ (1\le r<N).
\]
For $1\le m<2N$, a finite geometric sum gives $\sum_{j=0}^{N-1}\cos(\pi m(j+1/2)/N)=0$. Then the product-to-sum identity for cosines gives orthonormality of the rows, and $\max_{r,j}\lvert U_{rj}\rvert\le\sqrt{2/N}$. Thus we can take $B=\sqrt2$. These examples illustrate that the only assumptions on the matrix are unitarity and the uniform entry bound.

Table~\ref{tab:comparison} summarizes the support and coefficient assumptions, recovery guarantees, and matrix models of related results. In Table~\ref{tab:comparison}, the Gaussian guarantee and the bounded-unitary guarantee for $M/N\to1$ allow linear sparsity. The other bounds contain logarithmic factors. For uniformly sampled rows of bounded unitary matrices, Theorem~\ref{th:main} is the first to establish an order-optimal linear sparsity guarantee at every fixed sampling fraction $\gamma\in(0,1)$.

\begin{table}[!ht]
\centering
\caption{Comparison of related results}
\label{tab:comparison}
\small
\setlength{\tabcolsep}{2.5pt}
\setbox\strutbox=\hbox{\vrule height 1.12\ht\strutbox depth 1.12\dp\strutbox width 0pt}
\begin{tabular}{@{}
  >{\raggedright\arraybackslash}m{3cm}
  >{\raggedright\arraybackslash}m{1.20cm}
  >{\raggedright\arraybackslash}m{2.3cm}
  >{\raggedright\arraybackslash}m{4.5cm}
  >{\raggedright\arraybackslash}m{\dimexpr\linewidth-3cm-1.20cm-2.3cm-4.5cm-8\tabcolsep\relax}
@{}}
\toprule
Result & Support & Coefficient & Guarantee & Matrix model\\
\midrule
Gaussian~\cite{almt,donoho06} & All & Arbitrary & $k\le c_\gamma M$ & Independent Gaussian entries\\
RIP for the discrete Fourier matrix~\cite{hr} & All & Arbitrary & $M\ge c k\log^2(2k)\log N$ & Random Fourier rows\\
Burstein et al.~\cite{bik} & All & Arbitrary & $M\ge c_{\varepsilon,b}k\log(2\mathrm eN/k)\log(2k)$ & Equal-modulus unitary and $M\le N/2$\\
RIPless~\cite{cp} & Fixed & Fixed & $M\ge c_\eta\kappa k\log N$ & Isotropic and incoherent random measurements\\
Tropp~\cite{tropp} & Random & Random phases & $\mu^2k\log(N/\eta)\le c$ & Low-coherence matrix and well-conditioned submatrix\\
Ruetz-Schnass~\cite{rs} & Random & Random signs & $k\le c_{\gamma,b}M/\log N$ & Random rows of an equal-modulus orthonormal matrix\\
Iosevich et al.~\cite{iklm} & All & Arbitrary & $k\le c_B N/[\log N(\log\log N)^6]$ & Bounded orthonormal matrix and uniform draws with replacement\\
Burstein et al.~\cite{bikhalf} & All & Arbitrary & $k\le c_{\alpha,B}N/(\log N\log\log N)$ & Bounded orthonormal matrix and uniform draws with replacement\\
Burstein et al.~\cite{krause} & All & Arbitrary & $k\le c_{p,b,B}N$ & Bounded unitary with uniformly omitted rows, $\gamma=M/N\to1$\\
Theorem~\ref{th:main} & Random & Arbitrary & $k\le c_{\gamma,B}M$ & Random bounded unitary rows\\
\bottomrule
\end{tabular}
\end{table}

\subsection{Why Random Support?}
Over the matrix class in Theorem~\ref{th:main}, the same high-probability guarantee at linear sparsity cannot hold for every prescribed support. To demonstrate this, we fix an integer $d\ge2$, let $N$ range over multiples of $d$, and take the following subset of the cyclic group $\mathbb Z_N$:
\[
 \mathcal S_0=\{0,d,2d,\ldots,N-d\},\quad \lvert \mathcal S_0\rvert=N/d.
\]
For the comb $\bm{x}=\bm{1}_{\mathcal S_0}$, the product of the discrete Fourier matrix with $\bm{x}$ is nonzero at exactly $d$ frequencies, as follows by summing $N/d$ roots of unity. A uniform set of $M=\lceil\gamma N\rceil$ rows misses all $d$ frequencies with probability
\begin{equation}
 \frac{\binom{N-d}{M}}{\binom N{M}}
 =\prod_{j=0}^{d-1}\frac{N-M-j}{N-j}
 \to(1-\gamma)^d.
 \label{eq:comb}
\end{equation}
In this case, $\bm{A}\bm{x}=0$, and BP gives zero rather than $\bm{x}$. By choosing $d>1/(\gamma c_{\gamma,1})$, we obtain linear sparsity $k=N/d\le c_{\gamma,1}M$, but the failure probability for the fixed support $\mathcal S_0$ is bounded below by a positive constant for all sufficiently large $N$ and therefore does not tend to zero. Under the same conditions, the failure probability on a random support is at most $N^{-b}$ for every fixed $b>0$ and all sufficiently large $N$.

\section{Proof of Theorem~\ref*{th:main}}\label{sec:proof}
We prove Theorem~\ref{th:main} using three key lemmas. To bound the expected maximum $\ell_1$ mass fraction on a Bernoulli support (Lemma~\ref{le:mean}), we first estimate the $\ell_\infty$ distance from a Bernoulli-Gaussian vector to the sampled row space (Lemma~\ref{le:approx}). Lemma~\ref{le:radius} bounds the Euclidean norm of every null vector with $\ell_1$ norm at most one and thus controls how much this maximum changes as the support varies. Finally, by coupling the Bernoulli samples with uniform samples of exactly $M$ rows and $k$ coordinates, we obtain the NSP with high probability and hence unique recovery by BP.

\subsection{Sparse Gaussian Vector Approximation}
For a unitary matrix $\bm{U}$ and a row set $\mathcal R\subseteq\mathcal I_N$, let
\[
 \bm{P}_{\mathcal R}=\bm{U}^*\operatorname{diag}(\bm{1}_{\mathcal R})\bm{U}
\]
be the orthogonal projection onto the span of the conjugate transposes of the selected rows. For any $\bm{w}\in\mathbb{C}^N$, we define
\begin{equation}
 d_{\mathcal R}(\bm{w})=\inf_{\bm{v}\in\operatorname{ran}\bm{P}_{\mathcal R}}\lVert \bm{w}-\bm{v}\rVert_\infty
 \label{eq:d}
\end{equation}
as the minimum maximum coordinate error in approximating $\bm{w}$ by a vector in this row space, where $\lVert \bm{w}-\bm{v}\rVert_\infty=\max_i|w_i-v_i|$.

For $0<q<1$, let $\bm{z}$ be a Bernoulli-Gaussian vector with entries $z_i=\xi_i g_i$, where $\xi_i\sim\mathrm{Bernoulli}(q)$, $g_i\sim\mathcal N(0,1)$, and all $2N$ variables are mutually independent. Can a vector $\bm{v}$ in the sampled row space approximate $\bm{z}$ to within a fixed tolerance in every coordinate simultaneously? Lemma~\ref{le:approx} shows that, for a suitable fixed Bernoulli density $q$, $d_{\mathcal R}(\bm{z})\le 2t$ with high probability, where $t$ is a small fixed positive constant.

\begin{trivlist}
\item\leavevmode\refstepcounter{lemma}%
\makeatletter
\NR@gettitle{Sparse Gaussian Vector Approximation}%
\makeatother
\label{le:approx}%
\hspace{\parindent}{\itshape Lemma \thelemma{} (Sparse Gaussian Vector Approximation):}\hspace{.5em}%
Fix $0<a<1/8$, $t=1/100$, $B\ge1$, and a unitary matrix $\bm{U}$ satisfying $\max_{i,j}\lvert U_{ij}\rvert\le B/\sqrt N$. Let $L=\lceil\log_2\log N\rceil$ and $\alpha_j=a2^{-j}$. We define the row sets $\mathcal R_1,\ldots,\mathcal R_L$ and the final row set $\mathcal R_*$ by independent draws across rows and batches. Each row is included in $\mathcal R_j$ with probability $\alpha_j$ and in $\mathcal R_*$ with probability $a$. The union $\mathcal R=\mathcal R_*\cup\bigcup_{j=1}^L\mathcal R_j$ is a Bernoulli row set with common inclusion probability
\[
 u=1-(1-a)\prod_{j=1}^L(1-\alpha_j)\in[a,2a].
\]
There exists $q=q(a,B)\in(0,1/200]$ such that
\begin{equation}
 \mathbb{P}_{\mathcal R,\bm{\xi},\bm{g}}\{d_{\mathcal R}(\bm{z})>2t\}\le N^{-\omega(1)}
 \label{eq:approxfinal}
\end{equation}
holds for all sufficiently large $N$ when the pair $(\bm{\xi},\bm{g})$ is drawn independently of the row sets.
\end{trivlist}

\begin{IEEEproof}
First, we construct a row space approximation in successive rounds, passing only the excess coordinate error to the next round. Second, we bound the largest transformed coefficient of each residual. Third, we use this bound to prove that the residual energy stays below a decreasing sequence of thresholds with high probability. Finally, we use the last batch to control all coordinate errors simultaneously and sum the row space contributions to obtain the desired approximation.

\emph{Step 1. Construct the approximation and residuals.}
For $s>0$, let $C_s$ be the Euclidean projection onto the product of disks $\mathcal C_s=\{\bm{v}\in\mathbb{C}^N:\lvert v_i\rvert\le s\text{ for all }i\}$, and let $T_s=I-C_s$, where $I$ is the identity map on $\mathbb{C}^N$. Since $C_s$ acts coordinatewise, $\lvert (T_s\bm{v})_i\rvert=(\lvert v_i\rvert-s)_+$ for every $\bm{v}\in\mathbb{C}^N$, and both $C_s$ and $T_s$ are odd. We then need to prove that $T_s$ is $1$-Lipschitz in Euclidean distance. The minimizing property of $C_s$ gives $\Re\langle \bm{x}-C_s\bm{x},\bm{v}-C_s\bm{x}\rangle\le0$ for every $\bm{v}\in\mathcal C_s$. Taking $\bm{v}=C_s\bm{y}$ and adding the same inequality with $\bm{x}$ and $\bm{y}$ interchanged gives
\[
 \Re\langle \bm{x}-\bm{y},C_s\bm{x}-C_s\bm{y}\rangle\ge\lVert C_s\bm{x}-C_s\bm{y}\rVert_2^2.
\]
Expanding $\lVert (I-C_s)\bm{x}-(I-C_s)\bm{y}\rVert_2^2$ gives the claimed Lipschitz bound.

Starting with $\bm{r}_0=\bm{z}=\operatorname{diag}(\bm{\xi})\bm{g}$, we define the recursion for $v_0\in(0,1]$ as
\begin{align}
 t_j&=t2^{-j},\quad v_j=v_0 2^{-6j},\notag\\
 \bm{e}_j&=(\bm{I}-\alpha_j^{-1}\bm{P}_{\mathcal R_j})\bm{r}_{j-1},\quad
 \bm{r}_j=T_{t_j}\bm{e}_j,
 \label{eq:recursion}
\end{align}
where the subscript $j$ indexes the rounds of the recursion, $1\le j\le L$. Since $T_{t_j}=I-C_{t_j}$, we can decompose the error as $\bm{e}_j=C_{t_j}\bm{e}_j+T_{t_j}\bm{e}_j=C_{t_j}\bm{e}_j+\bm{r}_j$. The clipped part $C_{t_j}\bm{e}_j$ meets the coordinate error budget $t_j$, and the excess $\bm{r}_j$ passes to the next round. Since $\mathbb{E}\bm{P}_{\mathcal R_j}=\alpha_j\bm{I}$, $\bm{e}_j$ has conditional mean zero given the preceding rounds and the initial vector. We next show that $\lVert \bm{r}_j\rVert_2^2\le Nv_j$ throughout the iteration with high probability. Setting $q=\min(v_0/8,1/200)$ gives $\mathbb{E}[\xi_i g_i^2]=q<v_0$. For $\lambda<1/2$, the moment generating function of $\xi_i g_i^2$ is $1-q+q(1-2\lambda)^{-1/2}$. Therefore, the exponential Markov bound gives
\begin{equation}
 \mathbb{P}\{\lVert \bm{r}_0\rVert_2^2>Nv_0\}\le e^{-c_{q,v_0}N}.
 \label{eq:initial-energy}
\end{equation}

\emph{Step 2. Bound the transformed residual coefficients.}
With $\bm{\xi}$ and the first $j$ row sets $\mathcal R_1,\ldots,\mathcal R_j$ fixed, $\bm{g}$ remains a standard real Gaussian vector and the map $\bm{g}\mapsto\bm{r}_j$ is odd. We define
\[
 K_j:=\prod_{i=1}^j\alpha_i^{-1},\quad K_0=1.
\]
The diagonal entries of $\operatorname{diag}(\bm{\xi})$ are zero or one, so the map $\bm{g}\mapsto\operatorname{diag}(\bm{\xi})\bm{g}$ cannot increase Euclidean distances. In round $i$, \eqref{eq:recursion} first applies $\bm{I}-\alpha_i^{-1}\bm{P}_{\mathcal R_i}$ and then $T_{t_i}$. The linear map acts by $1-\alpha_i^{-1}$ on the range of $\bm{P}_{\mathcal R_i}$ and by $1$ on its orthogonal complement, so its operator norm is at most $\alpha_i^{-1}$. Since $T_{t_i}$ is $1$-Lipschitz, each round increases distances by at most a factor of $\alpha_i^{-1}$. Multiplying these bounds over the first $j$ rounds gives
\[
 \operatorname{Lip}(\bm{g}\mapsto\bm{r}_j)\le K_j.
\]
Since each row of $\bm{U}$ has unit Euclidean norm, the real and imaginary parts of $(\bm{U}\bm{r}_j)_\omega$ are $K_j$-Lipschitz, and both have mean zero by oddness and Gaussian symmetry. Gaussian concentration holds with the same constants for every fixed support indicator $\bm{\xi}$ and every choice of the first $j$ row sets. Averaging over $\bm{\xi}$ and these row sets and taking a union bound gives
\begin{equation}
 \mathbb{P}\left\{\max_{0\le j\le L}\lVert \bm{U}\bm{r}_j\rVert_\infty>N^{1/16}\right\}
 \le4N(L+1)\exp[-cN^{1/8}/K_L^2]=N^{-\omega(1)}.
 \label{eq:maxfreq}
\end{equation}
Since $\log K_L=L\log(1/a)+L(L+1)\log(2)/2=o(\log N)$, for large $N$ we have $K_L\le N^{1/32}$ and hence $N^{1/8}/K_L^2\ge N^{1/16}$. The bound in \eqref{eq:maxfreq} thus decays faster than every inverse power of $N$, even though transformed coefficients at different rounds can be dependent.

\emph{Step 3. Control the residual energy across rounds.}
Let $\mathcal F_{j-1}=\sigma(\bm{\xi},\bm{g},\mathcal R_1,\ldots,\mathcal R_{j-1})$ record the history before round $j$. The new batch has indicator vector $\bm{d}=\bm{1}_{\mathcal R_j}$, with $\omega$th entry $d_\omega$ equal to one if $\omega\in\mathcal R_j$ and zero otherwise. Since $\bm{P}_{\mathcal R_j}=\bm{U}^*\operatorname{diag}(\bm{1}_{\mathcal R_j})\bm{U}$ and $\bm{U}^*\bm{U}=\bm{I}$, the error vector in the recursion is
\begin{equation}
 \bm{e}_j=\bm{U}^*\operatorname{diag}(\bm{1}-\bm{d}/\alpha_j)\bm{U}\bm{r}_{j-1},
 \label{eq:error-vector}
\end{equation}
where $\bm{1}$ is the all-ones vector. For a fixed coordinate $i$, \eqref{eq:error-vector} can be rewritten as
\begin{equation}
 (\bm{e}_j)_i=\sum_\omega\overline{U_{\omega i}}(1-d_\omega/\alpha_j)(\bm{U}\bm{r}_{j-1})_\omega.
 \label{eq:coord}
\end{equation}
With the residual $\bm{r}_{j-1}$ fixed by the history $\mathcal F_{j-1}$, the indicators $d_\omega$ remain independent Bernoulli$(\alpha_j)$ variables. The summands in \eqref{eq:coord} are therefore conditionally independent and have conditional mean zero because $\mathbb{E}[1-d_\omega/\alpha_j\mid\mathcal F_{j-1}]=0$. We can then apply Bernstein's inequality \eqref{eq:bern} to the real and imaginary parts of the sum in \eqref{eq:coord}.

For the induction step, fix a history for which $\lVert \bm{r}_{j-1}\rVert_2^2\le Nv_{j-1}$ and $\lVert \bm{U}\bm{r}_{j-1}\rVert_\infty\le N^{1/16}$. The first bound holds with high probability at $j=1$ by \eqref{eq:initial-energy}, and the second holds with high probability in all rounds simultaneously by \eqref{eq:maxfreq}. Using $\lvert U_{\omega i}\rvert\le B/\sqrt N$ and $\lvert 1-d_\omega/\alpha_j\rvert\le1/\alpha_j$, we obtain for each summand
\[
 \lvert \overline{U_{\omega i}}(1-d_\omega/\alpha_j)(\bm{U}\bm{r}_{j-1})_\omega\rvert
 \le H_j:=\frac{BN^{-7/16}}{\alpha_j}.
\]
Since $\mathbb{E}[(1-d_\omega/\alpha_j)^2\mid\mathcal F_{j-1}]=(1-\alpha_j)/\alpha_j$, the sum of the conditional second absolute moments satisfies
\begin{align*}
 \frac{1-\alpha_j}{\alpha_j}\sum_\omega\lvert U_{\omega i}\rvert^2\lvert (\bm{U}\bm{r}_{j-1})_\omega\rvert^2
 &\le\frac{B^2}{N\alpha_j}\lVert \bm{U}\bm{r}_{j-1}\rVert_2^2\\
 &\le V_j:=\frac{B^2v_{j-1}}{\alpha_j},
\end{align*}
where the last inequality uses $\lVert \bm{U}\bm{r}_{j-1}\rVert_2=\lVert \bm{r}_{j-1}\rVert_2$.

If a complex number has modulus greater than $w$, its real or imaginary part has absolute value greater than $w/\sqrt2$. Applying \eqref{eq:bern} to both parts and absorbing the factor of $\sqrt2$ into the absolute constant gives
\begin{equation}
 \mathbb{P}\{\lvert (\bm{e}_j)_i\rvert>w\mid\mathcal F_{j-1}\}
 \le4e^{-c\min(w^2/V_j,\,w/H_j)}
 \label{eq:coordtail}
\end{equation}
for every $w>0$. For the conditional expectation of the squared excess, we have
\[
 \mathbb{E}[(\lvert (\bm{e}_j)_i\rvert-t_j)_+^2\mid\mathcal F_{j-1}]
 =\int_0^\infty2s\,\mathbb{P}\{\lvert (\bm{e}_j)_i\rvert>t_j+s\mid\mathcal F_{j-1}\}\,ds.
\]
Using \eqref{eq:coordtail} in this integral gives, for absolute constants $C,c>0$,
\[
 \mathbb{E}[(\lvert (\bm{e}_j)_i\rvert-t_j)_+^2\mid\mathcal F_{j-1}]
 \le C V_j e^{-ct_j^2/V_j}+C H_j^2e^{-ct_j/H_j}.
\]
Since $|(\bm{r}_j)_i|=(|(\bm{e}_j)_i|-t_j)_+$, summing over $i=1,\ldots,N$ and dividing by $N$ gives
\begin{equation}
 N^{-1}\mathbb{E}[\lVert \bm{r}_j\rVert_2^2\mid\mathcal F_{j-1}]
 \le \underbrace{C V_j e^{-c t_j^2/V_j}}_{\text{variance term}}
 +\underbrace{C H_j^2 e^{-c t_j/H_j}}_{\text{bounded-summand term}},
 \label{eq:itermean}
\end{equation}
which controls the conditional mean energy.

We bound each term in \eqref{eq:itermean} by $v_j/64$ to keep the conditional mean energy per coordinate at most $v_j/32$, leaving a margin for sampling fluctuations. To control the variance term, we introduce the ratios
\begin{equation}
 \frac{V_j}{v_j}=D2^j,\quad
 \frac{t_j^2}{V_j}=\beta 2^{3j},
 \label{eq:ratios}
\end{equation}
where $D=64B^2/a$ and $\beta=at^2/(64B^2v_0)$. By \eqref{eq:ratios}, the variance term divided by $v_j$ is $CD\,2^j e^{-c\beta 2^{3j}}$. Choosing $v_0\in(0,1]$ sufficiently small makes $\beta$ large enough that this ratio is at most $1/64$ for every $j\ge1$.

For the bounded-summand term, $L=\lceil\log_2\log N\rceil$ implies that for $j\le L$,
\[
 H_j=\frac{B2^j}{a}N^{-7/16}\le\frac{2B}{a}(\log N)N^{-7/16},\quad
 v_j\ge\frac{v_0}{(2\log N)^6}.
\]
Consequently, $CH_j^2/v_j=O((\log N)^8N^{-7/8})=o(1)$ uniformly for $1\le j\le L$. Thus the bounded-summand term is at most $v_j/64$ at every round for all sufficiently large $N$. Adding the two terms bounds the right side of \eqref{eq:itermean} by $v_j/32$. Thus $v_0$ and $q=\min(v_0/8,1/200)$ are fixed positive constants that depend only on $a$, $B$, and $t$ and do not vary with $N$.

Although the conditional mean of $\lVert \bm{r}_j\rVert_2^2$ is at most $Nv_j/32$, the residual passed to the next round can have energy greater than $Nv_j$ for a particular draw of $\mathcal R_j$. We next bound the conditional probability of this event. Given $\mathcal F_{j-1}$, the coordinates of $\bm{d}$ remain independent Bernoulli variables. To apply convex concentration, we use the affine formula \eqref{eq:error-vector} to extend $\bm{d}\mapsto\bm{e}_j(\bm{d})$ from the vertices $\{0,1\}^N$ to $[0,1]^N$ and, more generally, to $\mathbb{R}^N$. The Euclidean norm of the excess equals the distance from $\bm{e}_j(\bm{d})$ to $\mathcal C_{t_j}$, so we define
\[
 F(\bm{d})=\lVert T_{t_j}\bm{e}_j(\bm{d})\rVert_2=\operatorname{dist}(\bm{e}_j(\bm{d}),\mathcal C_{t_j}).
\]
The distance to a convex set is convex, which follows by taking convex combinations of nearest points, and it is $1$-Lipschitz by the triangle inequality. The linear part of $\bm{d}\mapsto\bm{e}_j(\bm{d})$ is $-\alpha_j^{-1}\bm{U}^*\operatorname{diag}(\bm{U}\bm{r}_{j-1})\bm{d}$, whose operator norm is $\alpha_j^{-1}\lVert \bm{U}\bm{r}_{j-1}\rVert_\infty$. For $j\le L$, $\alpha_j^{-1}\le2\log N/a$, and on the history under consideration $\lVert \bm{U}\bm{r}_{j-1}\rVert_\infty\le N^{1/16}$. Hence $\alpha_j^{-1}\lVert \bm{U}\bm{r}_{j-1}\rVert_\infty\le N^{1/8}$ for large $N$, which bounds the Lipschitz constant of $F$. Moreover, \eqref{eq:itermean} gives $\mathbb{E}F^2\le Nv_j/32$. Markov's inequality gives
\[
 \mathbb{P}\{F>\sqrt{Nv_j}/4\}\le\frac{\mathbb{E}F^2}{Nv_j/16}\le\frac12,
\]
thus $\mathbb{P}\{F\le\sqrt{Nv_j}/4\}\ge1/2$, and we may select a median $m_F\le\sqrt{Nv_j}/4$. Applying \eqref{eq:convex} to the gap between this median and $\sqrt{Nv_j}$ gives
\begin{equation}
 \mathbb{P}\{\lVert \bm{r}_j\rVert_2>\sqrt{Nv_j}\mid\mathcal F_{j-1}\}
 \le4e^{-cN^{3/4}v_j}.
 \label{eq:energytail}
\end{equation}
Eq.~\eqref{eq:energytail} bounds the conditional probability that the residual energy exceeds $Nv_j$ in round $j$.

We now show that the energy bounds hold simultaneously in all $L$ rounds with high probability. Let $\tau$ be the first round $j\in\{1,\ldots,L\}$ in which $\lVert \bm{r}_j\rVert_2^2>Nv_j$. If no such round occurs, set $\tau=\infty$. For each round, we define the event
\[
 X_{j-1}=\{\lVert \bm{r}_i\rVert_2^2\le Nv_i,\ \lVert \bm{U}\bm{r}_i\rVert_\infty\le N^{1/16}\text{ for all }0\le i<j\}.
\]
The event $X_{j-1}$ depends only on the first $j-1$ rounds and on $\bm{\xi},\bm{g}$, so it belongs to $\mathcal F_{j-1}$. The conditional bound \eqref{eq:energytail} gives
\[
 \mathbb{P}\bigl(X_{j-1}\cap\{\lVert \bm{r}_j\rVert_2^2>Nv_j\}\bigr)
 =\mathbb{E}\!\left[\bm{1}_{X_{j-1}}\mathbb{P}\{\lVert \bm{r}_j\rVert_2^2>Nv_j\mid\mathcal F_{j-1}\}\right]
 \le4e^{-cN^{3/4}v_j}.
\]
Write $X_L$ for the event that $\lVert \bm{r}_i\rVert_2^2\le Nv_i$ and $\lVert \bm{U}\bm{r}_i\rVert_\infty\le N^{1/16}$ for all $0\le i\le L$. If the initial energy and all transformed coefficients satisfy these bounds, then $\tau=j$ implies $X_{j-1}$. Therefore, by \eqref{eq:initial-energy}, \eqref{eq:maxfreq}, and \eqref{eq:energytail},
\[
\begin{aligned}
 \mathbb{P}(X_L^c)
 &\le \mathbb{P}\{\lVert \bm{r}_0\rVert_2^2>Nv_0\}
     +\mathbb{P}\!\left\{\max_{0\le i\le L}\lVert \bm{U}\bm{r}_i\rVert_\infty>N^{1/16}\right\}\\
 &\quad+\sum_{j=1}^L\mathbb{P}\bigl(X_{j-1}\cap\{\lVert \bm{r}_j\rVert_2^2>Nv_j\}\bigr)\\
 &\le e^{-c_{q,v_0}N}+4N(L+1)e^{-cN^{1/8}/K_L^2}
       +4L e^{-cN^{3/4}v_L}.
\end{aligned}
\]
The last term bounds $\sum_{j=1}^L4e^{-cN^{3/4}v_j}$ since $v_j\ge v_L$. With $v_L\ge v_0/(2\log N)^6$ and $K_L\le N^{1/32}$ for sufficiently large $N$, each of the three terms is $N^{-\omega(1)}$, so $\mathbb{P}(X_L^c)=N^{-\omega(1)}$.

\emph{Step 4. Construct the final row space approximation.}
It remains to construct a single vector $\bm{v}$ in the sampled row space with $\lVert \bm{z}-\bm{v}\rVert_\infty\le2t$, as required by \eqref{eq:d} and \eqref{eq:approxfinal}. On $X_L$, the bound $\lVert \bm{r}_L\rVert_2^2\le Nv_L$ still allows an individual coordinate of $\bm{r}_L$ to exceed $t$ in modulus. We use the final batch $\mathcal R_*$ to approximate $\bm{r}_L$ to within $t$ in every coordinate, then add this last row space contribution to those from the first $L$ rounds. The error from the final batch is $\bm{e}_*=(\bm{I}-\bm{P}_{\mathcal R_*}/a)\bm{r}_L$, and the parameters in \eqref{eq:coordtail} are now taken as
\[
 V_*=B^2v_L/a\le B^2v_0/[a(\log N)^6],\quad H_*=BN^{-7/16}/a.
\]
Applying \eqref{eq:coordtail} with $V_*,H_*$ at the fixed threshold $t$ and summing over the $N$ coordinates gives failure probability at most $4N\exp[-c_{a,B,v_0}(\log N)^6]$. Hence, $\lVert \bm{e}_*\rVert_\infty\le t$ holds with probability at least $1-N^{-\omega(1)}$.

To construct $\bm{v}$, we first derive the identities
\[
 \bm{r}_{j-1}=\alpha_j^{-1}\bm{P}_{\mathcal R_j}\bm{r}_{j-1}+C_{t_j}\bm{e}_j+\bm{r}_j,
 \quad
 \bm{r}_L=a^{-1}\bm{P}_{\mathcal R_*}\bm{r}_L+\bm{e}_*.
\]
Summing the first identity over $j=1,\ldots,L$ cancels the intermediate residuals $\bm{r}_1,\ldots,\bm{r}_{L-1}$ and gives
\[
 \bm{z}=\bm{r}_0=\sum_{j=1}^{L}\alpha_j^{-1}\bm{P}_{\mathcal R_j}\bm{r}_{j-1}
 +\sum_{j=1}^{L}C_{t_j}\bm{e}_j+\bm{r}_L.
\]
Substituting $\bm{r}_L=a^{-1}\bm{P}_{\mathcal R_*}\bm{r}_L+\bm{e}_*$, we can construct
\[
 \bm{v}=\sum_{j=1}^L\alpha_j^{-1}\bm{P}_{\mathcal R_j}\bm{r}_{j-1}
          +a^{-1}\bm{P}_{\mathcal R_*}\bm{r}_L,
\]
and then
\[
 \bm{z}-\bm{v}=\sum_{j=1}^L C_{t_j}\bm{e}_j+\bm{e}_*.
\]
Every projection in $\bm{v}$ uses rows in $\mathcal R$, and thus $\bm{v}\in\operatorname{ran}\bm{P}_{\mathcal R}$. Since $\lVert C_{t_j}\bm{e}_j\rVert_\infty\le t_j$ and $\lVert \bm{e}_*\rVert_\infty\le t$ on the successful final draw, $\lVert \bm{z}-\bm{v}\rVert_\infty\le\sum_{j=1}^L t_j+t\le2t$. Adding the probability of a failed final draw on $X_L$ to $\mathbb{P}(X_L^c)$ proves \eqref{eq:approxfinal}.
\end{IEEEproof}

\subsection{Support Mass and Radius Bounds}
We now relate the approximation error in Lemma~\ref{le:approx} to the $\ell_1$ mass that a null vector can place on a random support. For a fixed row set $\mathcal R$, define
\begin{align}
 \mathcal K_{\mathcal R}&=\{\bm{h}\in\ker\bm{P}_{\mathcal R}:\lVert \bm{h}\rVert_1\le1\},\notag\\
 Z_{\mathcal R}(\bm{x})&=\sup_{\bm{h}\in\mathcal K_{\mathcal R}}\sum_i x_i\lvert h_i\rvert,\quad \bm{x}\in\mathbb{R}^N.
 \label{eq:Z}
\end{align}
When $\bm{x}$ is the support indicator $\bm{1}_{\mathcal S}$, $Z_{\mathcal R}(\bm{1}_{\mathcal S})$ is the largest $\ell_1$ mass that a null vector of $\ell_1$ norm at most one can place on the support $\mathcal S$. The set $\mathcal K_{\mathcal R}$ is the intersection of the null space $\ker\bm{P}_{\mathcal R}$ with the closed $\ell_1$ unit ball. It is closed and bounded in $\mathbb{C}^N$, hence compact. Since the sum in \eqref{eq:Z} is continuous in $\bm{h}$, the supremum is attained.

\subsubsection{Expected maximum mass on a Bernoulli support}
Fix a vector $\bm{w}\in\mathbb{C}^N$. For any $\bm{v}\in\operatorname{ran}\bm{P}_{\mathcal R}$ and $\bm{h}\in\mathcal K_{\mathcal R}$, orthogonality gives $\langle \bm{v},\bm{h}\rangle=0$. By H\"older's inequality and $\lVert \bm{h}\rVert_1\le1$, we have
\[
 \Re\langle \bm{w},\bm{h}\rangle
 \le\lvert \langle \bm{w},\bm{h}\rangle\rvert
 =\lvert \langle \bm{w}-\bm{v},\bm{h}\rangle\rvert
 \le\lVert \bm{w}-\bm{v}\rVert_\infty\lVert \bm{h}\rVert_1
 \le\lVert \bm{w}-\bm{v}\rVert_\infty.
\]
Taking the supremum over $\bm{h}$ and then the infimum over $\bm{v}$ yields
\begin{equation}
 \sup_{\bm{h}\in\mathcal K_{\mathcal R}}\Re\langle \bm{w},\bm{h}\rangle
 \le\inf_{\bm{v}\in\operatorname{ran}\bm{P}_{\mathcal R}}\lVert \bm{w}-\bm{v}\rVert_\infty
 =d_{\mathcal R}(\bm{w}).
 \label{eq:duality}
\end{equation}

By \eqref{eq:Z}, the bound in \eqref{eq:nsp} is equivalent to $Z_{\mathcal R}(\bm{1}_{\mathcal S})\le1/3$. To prove that this bound holds with high probability, we first show that the expected maximum $\ell_1$ mass on a Bernoulli support is less than $1/8$. The next lemma proves this estimate using \eqref{eq:duality} and Gaussian process comparison.

\begin{trivlist}
\item\leavevmode\refstepcounter{lemma}%
\makeatletter
\NR@gettitle{Expected maximum mass on a Bernoulli support}%
\makeatother
\label{le:mean}%
\hspace{\parindent}{\itshape Lemma \thelemma{} (Expected maximum mass on a Bernoulli support):}\hspace{.5em}%
Let $q$ and $\mathcal R$ be as in Lemma~\ref{le:approx}, and draw $\bm{\xi}$ independently of $\mathcal R$ with independent Bernoulli$(q)$ coordinates. For all sufficiently large $N$, we have
\[
 \mathbb{P}_{\mathcal R}\{\mathbb{E}_{\bm{\xi}}Z_{\mathcal R}(\bm{\xi})<1/8\}\ge1-N^{-\omega(1)}.
\]
\end{trivlist}

\begin{IEEEproof}
We first bound the mean approximation error for a fixed row set. Let $E=\{d_{\mathcal R}(\bm{\xi}\odot\bm{g})\le2t\}$ be the event of successful approximation, and denote the upper bound on $\mathbb{P}(E^c)$ in \eqref{eq:approxfinal} by $\Delta=N^{-\omega(1)}$. Since $\mathbb{E}_{\mathcal R}\mathbb{P}(E^c\mid\mathcal R)=\mathbb{P}(E^c)\le\Delta$, Markov's inequality gives $\mathbb{P}_{\mathcal R}\{\mathbb{P}(E^c\mid\mathcal R)>\sqrt{\Delta}\}\le\sqrt{\Delta}$. Fix a row set for which $\mathbb{P}(E^c\mid\mathcal R)\le\sqrt{\Delta}$. The expectations over $\bm{\xi}$ and $\bm{g}$ below are conditional on this choice of $\mathcal R$.

On $E$, the approximation error is at most $2t$. On $E^c$, choosing the zero vector in the row space gives $d_{\mathcal R}(\bm{\xi}\odot\bm{g})\le\max_i|g_i|$. A union bound over the Gaussian coordinates gives
\[
 \mathbb{P}\{\max_i\lvert g_i\rvert>s\}\le2Ne^{-s^2/2}.
\]
Integrating the corresponding tail bound for $\max_i|g_i|^2$ above $2\log(2N)$ gives $\mathbb{E}\max_i|g_i|^2\le2\log(2N)+2$. Splitting the expectation over $E$ and $E^c$ and applying Cauchy-Schwarz yields
\[
\begin{aligned}
 \mathbb{E}d_{\mathcal R}(\bm{\xi}\odot\bm{g})
 &\le 2t+\mathbb{E}[\max_i|g_i|\,\bm{1}_{E^c}]\\
 &\le 2t+\bigl(\mathbb{E}\max_i|g_i|^2\bigr)^{1/2}\mathbb{P}(E^c\mid\mathcal R)^{1/2}.
\end{aligned}
\]
For the fixed row set, $\mathbb{P}(E^c\mid\mathcal R)^{1/2}\le\Delta^{1/4}$. Hence, for an absolute constant $C>0$, we have
\begin{equation}
 \mathbb{E}_{\bm{\xi},\bm{g}}d_{\mathcal R}(\bm{\xi}\odot\bm{g})
 \le2t+C\sqrt{\log(2N)}\,\Delta^{1/4}.
 \label{eq:condapprox}
\end{equation}

Then, we relate the expected maximum $\ell_1$ mass fraction to the mean approximation error in \eqref{eq:condapprox}. By writing $\xi_i=q+(\xi_i-q)$, we obtain the mean term $q\sum_i|h_i|\le q$ since $\lVert \bm{h}\rVert_1\le1$ for every $\bm{h}\in\mathcal K_{\mathcal R}$. To bound the centered part, let $\bm{\xi}'$ be an independent copy of $\bm{\xi}$, and draw independent uniform signs $\epsilon_i$ independently of the pair $(\bm{\xi},\bm{\xi}')$. Since $\xi_i-q=\mathbb{E}_{\bm{\xi}'}(\xi_i-\xi_i')$ for fixed $\bm{\xi}$, Jensen's inequality gives the first bound as
\begin{align*}
 \mathbb{E}Z_{\mathcal R}(\bm{\xi})
 &\le q+\mathbb{E}\sup_{\bm{h}\in\mathcal K_{\mathcal R}}
       \sum_i(\xi_i-\xi_i')\lvert h_i\rvert\\
 &=q+\mathbb{E}\sup_{\bm{h}\in\mathcal K_{\mathcal R}}
       \sum_i\epsilon_i(\xi_i-\xi_i')\lvert h_i\rvert\\
 &\le q+2\mathbb{E}\sup_{\bm{h}\in\mathcal K_{\mathcal R}}
       \sum_i\epsilon_i\xi_i\lvert h_i\rvert.
\end{align*}
The coordinate differences are independent and symmetric about zero, so multiplying them by the independent random signs preserves their joint distribution and gives the second line. The last line bounds the two sums separately and uses the fact that $(\bm{\epsilon},\bm{\xi})$ and $(-\bm{\epsilon},\bm{\xi}')$ have the same distribution. To pass from signs to Gaussians, let $g_i^{(1)}$ be independent standard real Gaussian variables, independent of $(\bm{\epsilon},\bm{\xi})$. For fixed $\bm{\xi}$, we have
\begin{align*}
 &\mathbb{E}_{\bm{\epsilon}}\sup_{\bm{h}\in\mathcal K_{\mathcal R}}\sum_i\epsilon_i\xi_i|h_i|\\
 &\quad\le\frac{1}{\mathbb{E}|g_1^{(1)}|}\mathbb{E}_{\bm{\epsilon},|\bm{g}^{(1)}|}\sup_{\bm{h}\in\mathcal K_{\mathcal R}}\sum_i\epsilon_i|g_i^{(1)}|\xi_i|h_i|\\
 &\quad=\sqrt{\frac\pi2}\,\mathbb{E}_{\bm{g}^{(1)}}\sup_{\bm{h}\in\mathcal K_{\mathcal R}}\sum_i g_i^{(1)}\xi_i|h_i|.
\end{align*}
The inequality follows from convexity. The equality uses $\mathbb{E}|g_i^{(1)}|=\sqrt{2/\pi}$ and $\epsilon_i|g_i^{(1)}|\sim\mathcal N(0,1)$.

To bound the expected supremum by the mean approximation error, we compare the Gaussian sum involving $|h_i|$ with one that is linear in $\Re h_i$ and $\Im h_i$. We define the centered real Gaussian processes as
\begin{align*}
 X_{\bm{h}}&=\sum_i g_i^{(1)}\xi_i\lvert h_i\rvert,\\
 Y_{\bm{h}}&=\sum_i\xi_i(g_i^{(1)}\Re h_i+g_i^{(2)}\Im h_i),
\end{align*}
where $\bm{h}$ ranges over $\mathcal K_{\mathcal R}$ and $\bm{g}^{(2)}$ is a standard real Gaussian vector independent of $(\bm{g}^{(1)},\bm{\xi})$. For any $\bm{h},\bm{h}'\in\mathcal K_{\mathcal R}$, the variances of the increments $X_{\bm{h}}-X_{\bm{h}'}$ and $Y_{\bm{h}}-Y_{\bm{h}'}$ are
\[
 \sum_i\xi_i^2(\lvert h_i\rvert-\lvert h_i'\rvert)^2
 \quad\text{and}\quad
 \sum_i\xi_i^2\lvert h_i-h_i'\rvert^2,
\]
respectively. By the reverse triangle inequality, $\bigl||h_i|-|h_i'|\bigr|\le|h_i-h_i'|$ for every $i$. Thus the Sudakov-Fernique inequality gives $\mathbb{E}\sup_{\bm{h}}X_{\bm{h}}\le\mathbb{E}\sup_{\bm{h}}Y_{\bm{h}}$. To justify the comparison on $\mathcal K_{\mathcal R}$, take nested finite subsets $F_m$ containing zero whose union is dense in this compact set. For each Gaussian realization, both processes are continuous in $\bm{h}$. Their maxima on $F_m$ are nonnegative and increase to their suprema on $\mathcal K_{\mathcal R}$. Therefore, monotone convergence extends the Sudakov-Fernique inequality from the finite sets $F_m$ to $\mathcal K_{\mathcal R}$.

To bound $\sup_{\bm{h}}Y_{\bm{h}}$, take the suprema of its two sums separately. For the first sum, apply \eqref{eq:duality} with $\bm{w}=\bm{\xi}\odot\bm{g}^{(1)}$. For the second, use $\bm{w}=\bm{\xi}\odot\bm{g}^{(2)}$ and replace $\bm{h}$ by $-\mathrm i\bm{h}$, which also belongs to $\mathcal K_{\mathcal R}$. Since $\bm{w}$ is real, $\Re\langle \bm{w},-\mathrm i\bm{h}\rangle=\sum_i w_i\Im h_i$. The two Gaussian vectors have the same distribution, hence
\[
 \mathbb{E}_{\bm{g}^{(1)},\bm{g}^{(2)}}\sup_{\bm{h}}Y_{\bm{h}}
 \le 2\mathbb{E}_{\bm{g}}d_{\mathcal R}(\bm{\xi}\odot\bm{g}).
\]
Averaging over $\bm{\xi}$ and combining the sign and Gaussian comparisons gives
\begin{equation}
 \mathbb{E}_{\bm{\xi}}Z_{\mathcal R}(\bm{\xi})
 \le q+4\sqrt{\pi/2}\,\mathbb{E}_{\bm{\xi},\bm{g}}
             d_{\mathcal R}(\bm{\xi}\odot\bm{g}).
 \label{eq:transfer}
\end{equation}

Finally, we substitute \eqref{eq:condapprox} into \eqref{eq:transfer}. Since $q\le1/200$ and $t=1/100$, we obtain $\mathbb{E}_{\bm{\xi}}Z_{\mathcal R}(\bm{\xi})\le1/200+4\sqrt{\pi/2}(2/100)+o(1)<1/8$ for sufficiently large $N$. The probability of drawing an exceptional row set is at most $\sqrt{\Delta}=N^{-\omega(1)}$.
\end{IEEEproof}

\subsubsection{Euclidean radius of $\mathcal K_{\mathcal R}$}
Lemma~\ref{le:mean} bounds the expected maximum mass on a Bernoulli support. To control the probability that $Z_{\mathcal R}(\bm{\xi})$ exceeds $1/3$, we also need a bound on its variation with the support indicator. The Euclidean radius of $\mathcal K_{\mathcal R}$ bounds the Lipschitz constant of $Z_{\mathcal R}$, and we estimate this radius in the following lemma.

\begin{trivlist}
\item\leavevmode\refstepcounter{lemma}%
\makeatletter
\NR@gettitle{Euclidean radius of $\mathcal K_{\mathcal R}$}%
\makeatother
\label{le:radius}%
\hspace{\parindent}{\itshape Lemma \thelemma{} (Euclidean radius of $\mathcal K_{\mathcal R}$):}\hspace{.5em}%
Suppose each row index is included in $\mathcal R$ independently with probability $u\ge a$. We have
\begin{equation}
 \sup_{\bm{h}\in\mathcal K_{\mathcal R}}\lVert \bm{h}\rVert_2
 \le a^{-1/2}N^{-1/8},
 \label{eq:radius}
\end{equation}
with probability at least $1-4N^2\exp(-c\sqrt N/B^2)$.
\end{trivlist}

\begin{IEEEproof}
Since $\mathbb{E}\bm{P}_{\mathcal R}=u\bm{I}$, we define $\bm{D}=\bm{P}_{\mathcal R}-u\bm{I}$ and obtain $D_{il}=\sum_\omega(\bm{1}_{\mathcal R}(\omega)-u)\overline{U_{\omega i}}U_{\omega l}$ by column orthogonality. For fixed $i,l$, the summands are independent and centered. Each row indicator takes values in $\{0,1\}$, so the range of either component of the $\omega$th summand has length at most $|U_{\omega i}||U_{\omega l}|$. The sum of the squared lengths is bounded by
\[
 \sum_\omega\lvert U_{\omega i}\rvert^2\lvert U_{\omega l}\rvert^2
 \le(B^2/N)\sum_\omega\lvert U_{\omega l}\rvert^2=B^2/N.
\]
Applying Hoeffding's inequality at $N^{-1/4}/\sqrt2$ to the real and imaginary parts and summing over all $N^2$ entries gives $\max_{i,l}|D_{il}|\le N^{-1/4}$ with failure probability at most $4N^2\exp(-c\sqrt N/B^2)$. On this event, every $\bm{h}\in\mathcal K_{\mathcal R}$ satisfies $\bm{D}\bm{h}=-u\bm{h}$. Expanding the quadratic form and applying the entrywise bound gives
\[
 u\lVert \bm{h}\rVert_2^2=\lvert \bm{h}^*\bm{D}\bm{h}\rvert
 \le N^{-1/4}\left(\sum_i\lvert h_i\rvert\right)^2.
\]
Since $\lVert \bm{h}\rVert_1\le1$ and $u\ge a$, taking square roots gives \eqref{eq:radius} simultaneously for all $\bm{h}\in\mathcal K_{\mathcal R}$.
\end{IEEEproof}

\subsection{Concentration and Coupling}
Lemma~\ref{le:mean} uses the approximation in Lemma~\ref{le:approx} to bound the mean of $Z_{\mathcal R}(\bm{\xi})$. The radius bound in Lemma~\ref{le:radius} controls the Lipschitz constant of $Z_{\mathcal R}$, so convex concentration gives $Z_{\mathcal R}(\bm{\xi})\le1/3$ with high probability. We then couple the Bernoulli samples to uniform samples of exactly $M$ rows and $k$ coordinates to obtain \eqref{eq:nsp} and hence unique recovery by BP.

\begin{IEEEproof}[Proof of Theorem~\ref{th:main}]
Set $a=\gamma/8$, take the density $q=q(a,B)$, and take the Bernoulli row set $\mathcal R$ from Lemma~\ref{le:approx}. By Lemmas~\ref{le:mean} and~\ref{le:radius}, both $\mathbb{E}_{\bm{\xi}} Z_{\mathcal R}(\bm{\xi})<1/8$ and \eqref{eq:radius} hold for the same $\mathcal R$ with probability at least $1-N^{-\omega(1)}$, and we fix such a row set.

By \eqref{eq:Z}, $Z_{\mathcal R}$ is a supremum of linear functions and hence convex on $\mathbb{R}^N$. Cauchy-Schwarz bounds its variation by
\[
 \lvert Z_{\mathcal R}(\bm{x})-Z_{\mathcal R}(\bm{y})\rvert
 \le\sup_{\bm{h}\in\mathcal K_{\mathcal R}}\lVert \bm{h}\rVert_2\lVert \bm{x}-\bm{y}\rVert_2.
\]
Thus \eqref{eq:radius} bounds the Lipschitz constant of $Z_{\mathcal R}$ by $a^{-1/2}N^{-1/8}$. To locate a median, use $Z_{\mathcal R}(\bm{\xi})\ge0$ and $\mathbb{E}_{\bm{\xi}}Z_{\mathcal R}(\bm{\xi})<1/8$. Markov's inequality gives $\mathbb{P}_{\bm{\xi}}\{Z_{\mathcal R}(\bm{\xi})\ge1/4\}<1/2$, so we may take a median $m_Z\le1/4$. If $Z_{\mathcal R}(\bm{\xi})>1/3$, then $Z_{\mathcal R}(\bm{\xi})-m_Z>1/12$. Applying \eqref{eq:convex} to the independent Bernoulli coordinates gives
\begin{equation}
 \mathbb{P}_{\bm{\xi}}\{Z_{\mathcal R}(\bm{\xi})>1/3\mid\mathcal R\}
 \le4\exp(-caN^{1/4}).
 \label{eq:tail}
\end{equation}
Adding the probability of an exceptional row set to \eqref{eq:tail} gives $Z_{\mathcal R}(\bm{\xi})\le1/3$ with joint failure probability $N^{-\omega(1)}$ over the Bernoulli rows and support.

We next transfer this bound to a uniform $k$-element support and a uniform $M$-element row set. To construct the support, draw a uniform permutation of $\mathcal I_N$ independently of $\mathcal R$. Then draw $J$ from the binomial distribution $\operatorname{Bin}(N,q)$ independently of both the permutation and $\mathcal R$. Use the first $J$ indices as the Bernoulli support of $\bm{\xi}$. The above construction has the required distribution because the size is binomial and all sets of a given size are equally likely. Let $\mathcal S$ consist of the first $k$ indices of the same permutation. Then $\mathcal S$ is uniform and is contained in the Bernoulli support whenever $J\ge k$. For $k\le qN/2$, Hoeffding's inequality gives
\[
 \mathbb{P}\{J<k\}\le\mathbb{P}\{J\le qN/2\}\le\exp(-q^2N/2).
\]
On $\{J\ge k\}$, every null vector has at most as much $\ell_1$ mass on $\mathcal S$ as on the Bernoulli support.

For the rows, extend $\mathcal R$ to $M$ rows by sampling uniformly from its complement if $|\mathcal R|\le M$. If $|\mathcal R|>M$, choose a uniform $M$-element subset of $\mathcal R$. Denote the resulting row set by $\mathcal R'$. Permuting the row indices preserves both the distribution of the Bernoulli row set and the rule for adding or removing rows. Thus all $M$-element sets are equally likely. The random choices used to obtain $\mathcal R'$ are independent of the support construction, so $\mathcal R'$ and $\mathcal S$ are independent. To bound the probability that rows must be removed, we use $u\le2a=\gamma/4$ and $M\ge\gamma N$. Hoeffding's inequality then gives
\[
 \mathbb{P}\{|\mathcal R|>M\}\le\exp[-2N(\gamma-u)^2].
\]
When $|\mathcal R|\le M$, adding rows gives $\mathcal R\subseteq\mathcal R'$. For every $\bm{h}$,
\[
 \lVert \bm{U}_{\mathcal R',:}\bm{h}\rVert_2^2=\bm{h}^*\bm{P}_{\mathcal R'}\bm{h}.
\]
Since $\bm{P}_{\mathcal R'}$ is an orthogonal projection, $\ker\bm{U}_{\mathcal R',:}=\ker\bm{P}_{\mathcal R'}\subseteq\ker\bm{P}_{\mathcal R}$. Thus, on $\{J\ge k,\ |\mathcal R|\le M\}$, restricting the support to $\mathcal S$ can only decrease the mass of each null vector, and adding rows can only shrink the null space. By \eqref{eq:Z} and homogeneity, the Bernoulli bound $Z_{\mathcal R}(\bm{\xi})\le1/3$ gives \eqref{eq:nsp} for every $\bm{h}\in\ker\bm{A}$ with $\bm{A}=\bm{U}_{\mathcal R',:}$. The coupling adds at most $\mathbb{P}\{J<k\}+\mathbb{P}\{|\mathcal R|>M\}$ to the failure probability.

For $k\le qN/2$, both coupling errors decay exponentially in $N$ for fixed $\gamma,B$. Therefore, the total failure probability is $N^{-\omega(1)}$, which is at most $N^{-b}$ for every fixed $b>0$ and all sufficiently large $N$.

We now verify BP recovery on the event in \eqref{eq:nsp}. For every $\bm{h}\in\ker\bm{A}$, we have
\[
 \lVert \bm{h}_{\mathcal S^c}\rVert_1-\lVert \bm{h}_{\mathcal S}\rVert_1
 =\lVert \bm{h}\rVert_1-2\lVert \bm{h}_{\mathcal S}\rVert_1
 \ge\frac13\lVert \bm{h}\rVert_1.
\]
For any $\bm{x}$ supported on $\mathcal S$, every other feasible vector has the form $\bm{x}+\bm{h}$ with $\bm{h}\in\ker\bm{A}$ and $\bm{h}\ne0$. The triangle inequality gives
\[
 \lVert \bm{x}+\bm{h}\rVert_1-\lVert \bm{x}\rVert_1
 \ge\lVert \bm{h}_{\mathcal S^c}\rVert_1-\lVert \bm{h}_{\mathcal S}\rVert_1
 \ge\frac13\lVert \bm{h}\rVert_1.
\]
Thus $\bm{x}$ is the unique solution of \eqref{eq:bp} for every $\bm{x}$ supported on $\mathcal S$.

Finally, we make the dependence of $c_{\gamma,B}$ on $\gamma$ and $B$ explicit. With $a=\gamma/8$, we have $D=512B^2/\gamma$ in \eqref{eq:ratios}. Choose $\beta=K\log(\mathrm e B^2/\gamma)$ with $K$ a sufficiently large absolute constant. Then $CD\,2^j e^{-c\beta 2^{3j}}$ decreases for $j\ge1$ and is at most $1/64$ at $j=1$. The resulting $v_0=at^2/(64B^2\beta)$ gives $q=v_0/8\le1/200$. Since $M=\lceil\gamma N\rceil\le2\gamma N$ for all sufficiently large $N$, the condition $k\le[q/(4\gamma)]M$ ensures $k\le qN/2$. Thus we may take $c_{\gamma,B}=q/(4\gamma)=C_0/[B^2\log(\mathrm e B^2/\gamma)]$, where $C_0$ is an absolute constant.
\end{IEEEproof}

\section{Conclusion}\label{sec:conclusion}
For every fixed sampling fraction $\gamma\in(0,1)$, Theorem~\ref{th:main} gives exact BP recovery at linear sparsity when the rows of a deterministic unitary matrix with $\max_{i,j}|U_{ij}|\le B/\sqrt N$ are sampled uniformly. When $k\le c_{\gamma,B}M$, BP simultaneously recovers all signals on an independent uniform $k$-element support, with failure probability at most $N^{-b}$ for every fixed $b>0$ and all sufficiently large $N$. This linear order is optimal, and Theorem~\ref{th:main} quantifies how $c_{\gamma,B}$ depends on $B$ and the sampling fraction $\gamma$. The theorem applies directly to a broad class of matrices, including discrete Fourier matrices, discrete cosine matrices, and Walsh-Hadamard matrices.

The proof uses independent batches of rows to approximate a sparse Gaussian vector in the $\ell_\infty$ norm. Gaussian process comparison converts the approximation error into a bound on the expected maximum $\ell_1$ mass on a Bernoulli support. The radius bound in Lemma~\ref{le:radius} then gives the Lipschitz bound needed for convex concentration, and coupling transfers the result to samples of fixed sizes.

Our guarantee relies on a random support. The Fourier example shows why it cannot extend to all supports of size $k$ simultaneously, as a uniform RIP-based guarantee would require. The proof focuses on establishing the asymptotically optimal linear order and does not optimize the constants in the intermediate estimates, so the resulting value of $c_{\gamma,B}$ is conservative. Future work could sharpen this constant and extend the recovery guarantee to noisy measurements.

\end{document}